\documentclass[10pt,twocolumn,letterpaper]{article}
\usepackage[margin=0.75in]{geometry}
\usepackage{newtxtext}
\usepackage[hyphens]{url}
\usepackage{graphicx}
\usepackage{natbib}
\usepackage{caption}
\usepackage{subcaption}
\usepackage{algorithm}
\usepackage{algorithmic}
\usepackage{amsmath}
\usepackage{amssymb}
\usepackage{booktabs}
\usepackage{tabularx}
\usepackage{array}
\usepackage{newfloat}
\usepackage{listings}
\usepackage[hidelinks]{hyperref}

\newcolumntype{Y}{>{\centering\arraybackslash}X}
\floatstyle{ruled}
\newfloat{listing}{tb}{lst}{}
\floatname{listing}{Listing}
\title{What Retrieval Measures and Reconstruction Needs:\\
Shared Content and Retrieval-Selective Alignment \\in Neural Visual Decoding}
\author{
  Wootaek Jeong$^{1}$\thanks{\texttt{wtjeong@korea.ac.kr}} \quad
  Sangmin Jo$^{1}$ \quad
  Heung-Il Suk$^{1}$\thanks{Corresponding author} \\[4pt]
  $^{1}$Department of Artificial Intelligence, Korea University
}
\date{}

\begin{document}
\maketitle

\begin{abstract}
Brain-to-image studies report strong retrieval and reconstruction, yet retrieval is a relative decision whose meaning depends on the candidate pool. Holding THINGS-EEG queries fixed, we replace each natural candidate with another image of its concept, either synthetic or real. Retrieval collapses alike in both cases, so standard retrieval largely reflects instance-level matching rather than directly measuring semantic decoding. For several top targets, ours included, even the image representation alone barely matches a photograph to its synthetic counterpart, so their collapse reflects the target rather than EEG. This is partly a product of alignment: appearance-invariant content transfers poorly from EEG, and aligning our target to EEG more than halves this matching. We then compare EEG conditions that each fine-tune the same REPA-pretrained generator through one single-vector interface. Interventions that change retrieval leave reconstruction statistically unchanged, and training the EEG encoder for reconstruction does not help. Analyses across and within conditions suggest that decodable content is shared by both tasks, whereas EEG--image alignment serves retrieval alone and reconstruction tracks content that nonlinear readouts recover better; removing the condition embedder's nonlinearity degrades generation. Our framework, which aligns EEG to a fused multi-encoder image target, attains 95.8\% (THINGS-EEG) and 59.7\% (THINGS-MEG) intra-subject 200-way Top-1 retrieval and the best reconstruction among compared conditions under the shared interface.
\end{abstract}

\section{Introduction}

\begin{figure}[t]
    \centering
    \begin{subfigure}[t]{0.47\columnwidth}
        \centering
        \includegraphics[width=\linewidth]{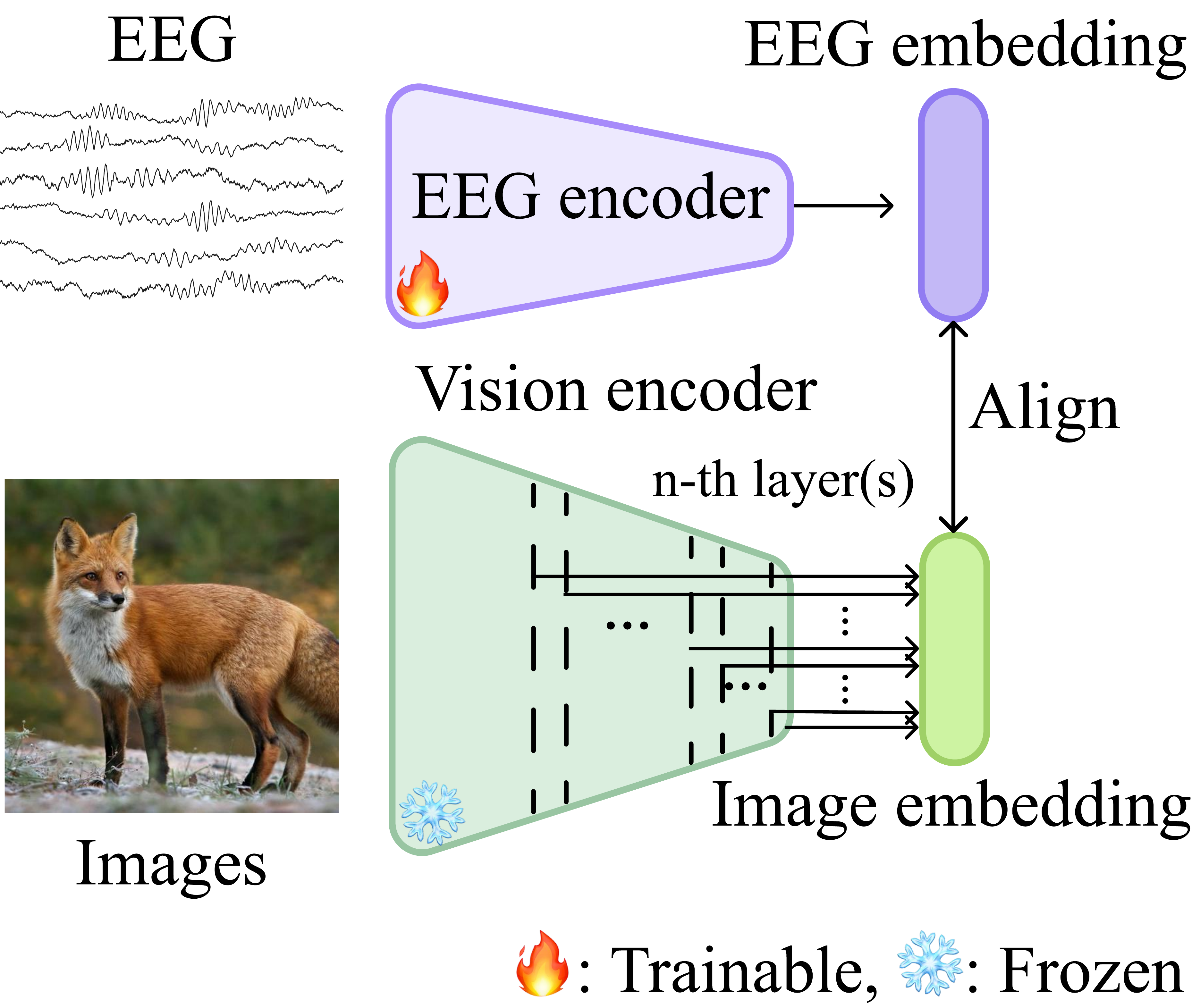}
        \caption{Natural-image retrieval.}
        \label{fig:standard_retrieval}
    \end{subfigure}
    \hfill
    \begin{subfigure}[t]{0.50\columnwidth}
        \centering
        \includegraphics[width=\linewidth]{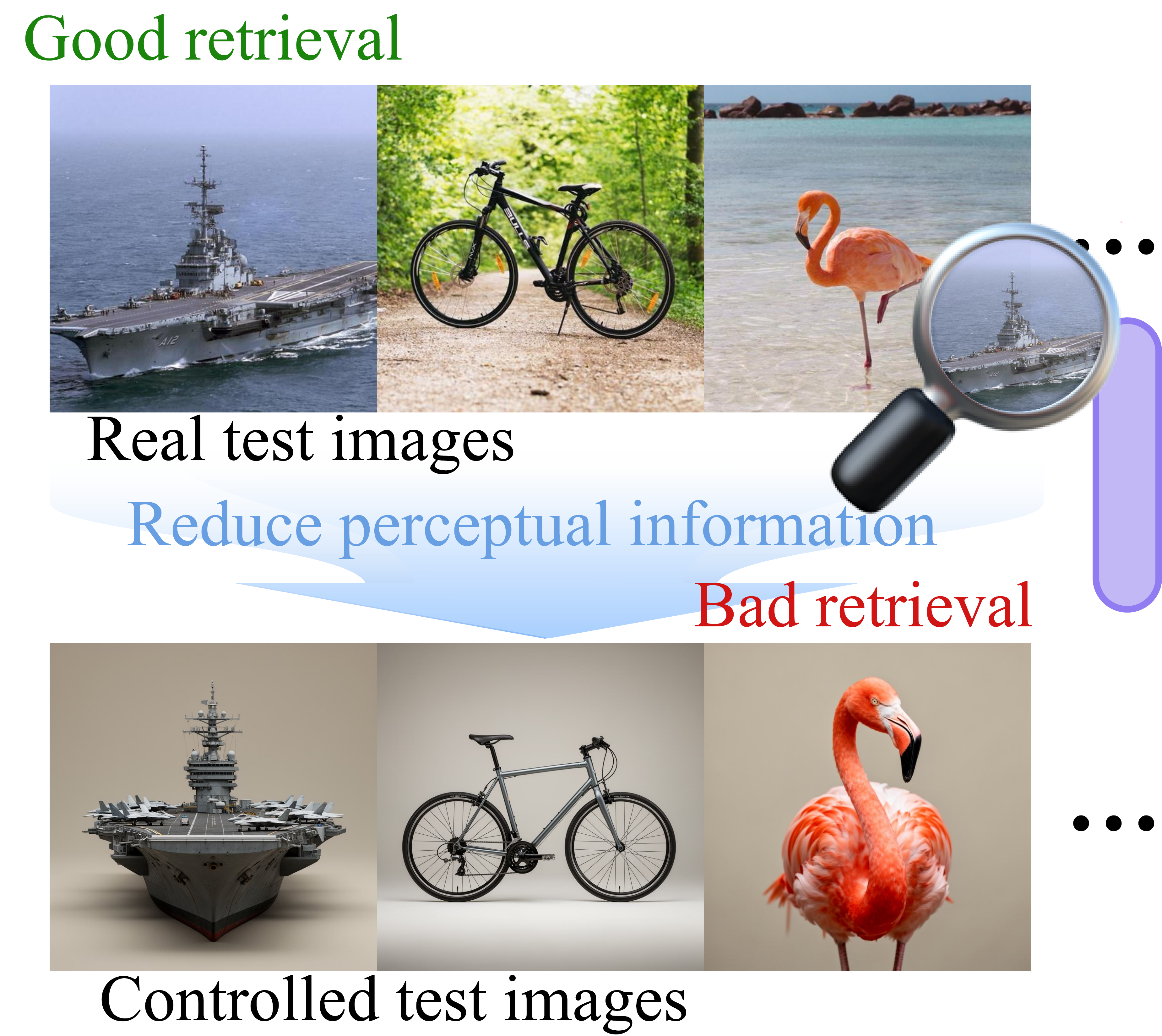}
        \caption{Instance-replaced retrieval.}
        \label{fig:controlled_retrieval}
    \end{subfigure}
    \caption{
    Candidate-pool intervention. EEG queries are fixed while each natural
    candidate is replaced by another image of the same concept, here a
    regeneration.
    }
    \label{fig:motivation}
\end{figure}

Recent methods align EEG or MEG signals with pretrained visual representations for zero-shot retrieval and reconstruction on THINGS-EEG and THINGS-MEG~\citep{gifford2022large,hebart2023things}, improving retrieval through richer visual supervision~\citep{jiang2026samga}, stronger EEG encoders~\citep{li2024visual}, or test-time calibration~\citep{huang2026sattc}. However, retrieval is a relative decision whose meaning depends on the candidate pool. Images of the same concept differ in color, texture, background, viewpoint, and composition, which we call appearance, so a model may identify the correct image from appearance cues without revealing what information is useful for generation.

We test this by fixing the EEG queries and replacing each natural candidate with another image of the same concept, either a synthetic regeneration or a different real photograph (Fig.~\ref{fig:motivation}; Table~\ref{tab:candidate_pool}). Both replacements collapse retrieval alike, so the drop reflects instance replacement rather than a shift to generated images. To see where appearance-invariant content is lost, we measure each target's ceiling: how well the image-side target alone, without EEG, matches a photograph to its regeneration by cosine similarity. The DINOv3 features on which every top natural-pool target builds have a ceiling at chance. What other branches add is largely lost on the way to EEG: in the strongest targets, ours included, alignment to EEG removes much of it, and EEG recovers only part of what remains. Natural-image retrieval thus largely reflects instance-level matching rather than directly measuring semantic decoding.

We next ask whether what retrieval favors also serves reconstruction. To isolate the neural condition, we fine-tune the same REPA-pretrained generator on every EEG condition through a shared single-vector interface. Learning our fused image target and changing the EEG input each shift retrieval while leaving reconstruction statistically unchanged, and training the encoder for reconstruction does not help. Within-condition tests and exploratory condition-level analyses agree: decodable content relates to both tasks, whereas EEG--image alignment relates to retrieval alone. Reconstruction is instead most closely associated with category information that linear readouts barely expose, and, separately, removing the condition embedder's nonlinearity degrades generation.

These findings shape the design. Because low-level content relates to both tasks, Stage~0 keeps the spatial structure of intermediate DINOv3 features through a spatial pyramid; because these features carry little linearly readable appearance-invariant content, it fuses them with globally discriminative and synthesis-oriented encoders. Stage~1 aligns EEG to this fused target, and Stage~2 fine-tunes a REPA-pretrained diffusion transformer~\citep{ma2024sit,yu2025repa} through a nonlinear condition embedder with the aligned encoder frozen, rather than conditioning a frozen diffusion model through a fixed or adapter-based interface~\citep{ye2023ip,li2024visual,zheng2026learning,yu2026d2fosa}.

Our contributions are:
\begin{itemize}
    \item A candidate-pool intervention, with a real-photograph control and an image-side ceiling, showing that natural-image retrieval largely reflects instance-level matching.

    \item A shared-generator protocol showing that decodable content relates to both tasks whereas EEG--image alignment relates to retrieval alone, and that reconstruction tracks category information recovered by nonlinear readouts.

    \item A framework that outperforms the protocol-matched baseline in all four retrieval settings on THINGS-EEG and THINGS-MEG and, under the shared-generator protocol, the compared EEG conditions on every reconstruction metric.
\end{itemize}
\section{Related Work}

\subsection{Brain-to-Image Retrieval and Neural Alignment}

Brain-to-image methods align EEG or MEG signals with pretrained visual representations for zero-shot retrieval~\citep{song2024decoding,li2024visual,huang2026sattc}. While some work varies the neural encoder or cross-subject handling~\citep{ubp,neurobridge,hyfi}, recent gains have largely come from richer visual supervision: intermediate, spatial, or multigranular features~\citep{jiang2026samga}, additional text and depth targets~\citep{zhang2025cognitioncapturer,cogcappro}, or pixel-level VAE representations alongside semantic CLIP features~\citep{zheng2026learning}. Evaluation, however, is almost always performed against natural-image candidate pools, in which object identity is entangled with appearance, background, and composition. \citet{du2026deepmodelsshallowalignment} attribute part of the reported gains to a granularity mismatch between neural signals and deep visual features, but the evaluation protocol itself is rarely treated as a variable. We instead intervene on the candidate pool, holding neural queries fixed while resampling instance appearance, and find that the relative effectiveness of visual targets changes substantially.

\subsection{Brain-to-Image Reconstruction}

Most EEG-to-image methods combine CLIP-aligned neural features with pretrained generative priors. ATM~\citep{li2024visual} pairs semantic guidance with a separately decoded blurry image, while CognitionCapturer~\citep{zhang2025cognitioncapturer} and Brain-Hive~\citep{zheng2026learning} condition frozen SDXL~\citep{podell2024sdxl} through diffusion priors or IP-Adapter interfaces~\citep{ye2023ip};
AVDE~\citep{dai2026avde} instead predicts visual tokens autoregressively. Since each system pairs its own condition with its own generator and interface, reported scores confound representation quality with pipeline capacity. We therefore re-evaluate heterogeneous conditions, including those of prior systems, under a single shared generator and an identical protocol.

Our generative design also differs. Representation-aligned diffusion transformers~\citep{ma2024sit,yu2025repa,zheng2026diffusion} keep the generator's internal representation tied to a visual representation space, which we exploit in two ways: the generator is fine-tuned directly on the aligned EEG condition rather than accessed through a frozen adapter, and its representation-alignment objective is retained during conditioning---unlike AVDE, which is autoregressive and drops it.

\begin{figure*}[t]
    \centering

    \begin{subfigure}[t]{0.5\textwidth}
        \centering
        \includegraphics[width=\linewidth]{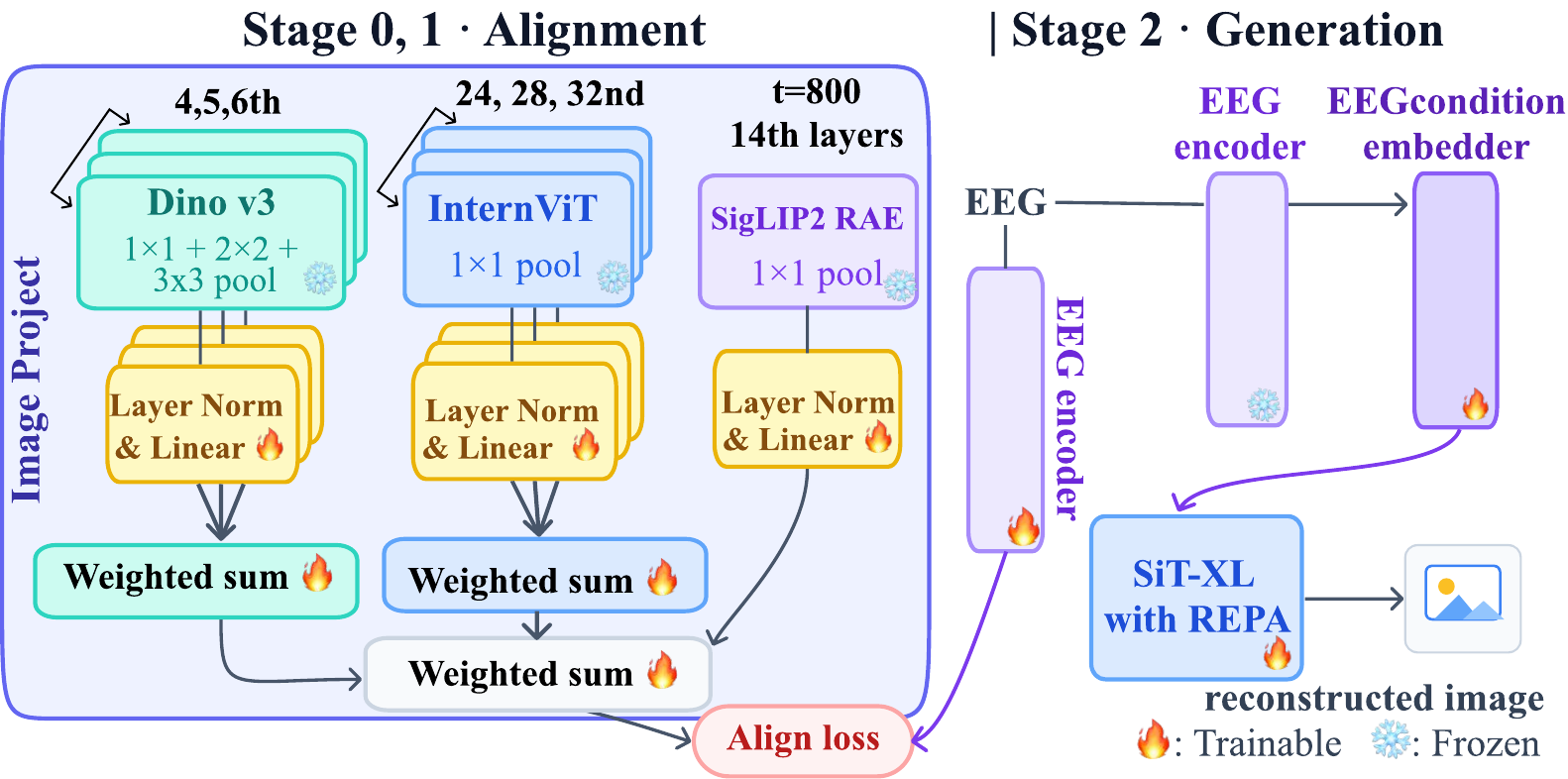}
        \caption{Overall alignment and generation framework.}
        \label{fig:method_overview}
    \end{subfigure}
    \hfill
    \begin{subfigure}[t]{0.495\textwidth}
        \centering
        \includegraphics[width=\linewidth]{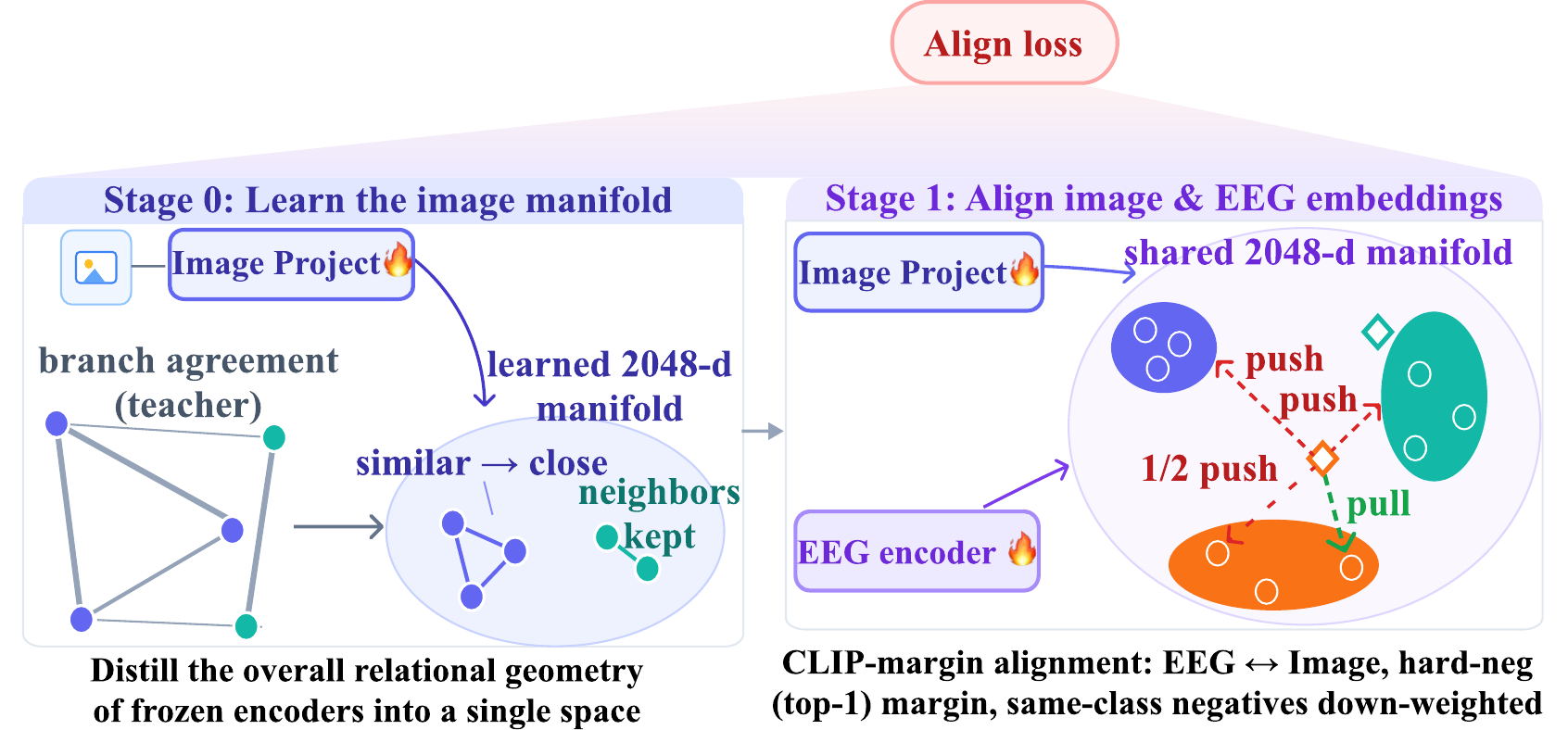}
        \caption{Image-manifold learning and neural alignment.}
        \label{fig:alignment_detail}
    \end{subfigure}

    \caption{
    Overview of the proposed neural-to-image decoding framework.
    (a) Image-side representation learning, neural alignment, and
    Transformer-based diffusion reconstruction.
    (b) Detailed illustration of image-manifold learning and
    neural-to-image embedding alignment.
    }
    \label{fig:main_method}
\end{figure*}

\section{Method}

\subsection{Overview}

We present a three-stage framework for image retrieval and reconstruction from neural signals, as illustrated in Fig.~\ref{fig:main_method}. Stage 0 constructs an image-side manifold from complementary pretrained visual representations. Stage 1 aligns modality-specific EEG and MEG encoders with this manifold for image retrieval. Stage 2 then fine-tunes a REPA-pretrained Transformer generator using the aligned EEG representation as its condition.

Let \(x_i\) denote an image and \(b_i^{(r)}\) its corresponding neural recording from modality \(r\in\{\mathrm{EEG},\mathrm{MEG}\}\). The image-side model produces a fused embedding \(f_i\), while the neural encoder produces \(e_i^{(r)}\). Both are represented in a shared \(d=2048\)-dimensional space and \(L_2\)-normalized for similarity computation.

\subsection{Learning the Image Manifold}

Stage 0 constructs an image-side manifold without using neural signals. We extract DINOv3~\citep{simeoni2025dinov3} features from blocks 4, 5, and 6, InternViT~\citep{chen2024internvl} features from layers 24, 28, and 32, and a block-14 feature from a SigLIP2-based RAE-DiT~\citep{siglip2,zheng2026diffusion}. These encoders are selected for complementary properties: intermediate DINOv3 features preserve local and spatial structure, InternViT provides globally discriminative semantics, and the RAE-DiT feature retains appearance information useful for synthesis. DINOv3 patch tokens are aggregated using \(1\times1\), \(2\times2\), and \(3\times3\) spatial pooling, whereas InternViT and RAE-DiT features are globally pooled. The RAE-DiT feature is extracted at diffusion timestep \(t=800\).

Each pooled branch representation \(h_i^{(m)}\) is mapped to the shared space
by a trainable LayerNorm and linear projection:

\begin{equation}
q_i^{(m)}
=
W_m\operatorname{LN}\!\left(h_i^{(m)}\right).
\end{equation}

The projected branches are hierarchically fused. Branches from the same visual encoder are first combined into group representations \(p_i^{(g)}\), which are then fused into the final image embedding:

\begin{equation}
p_i^{(g)}
=
\sum_{m\in\mathcal{M}_g}
\alpha_m^{(g)}q_i^{(m)},
\qquad
f_i
=
\sum_{g=1}^{G}\gamma_g p_i^{(g)}.
\end{equation}

The fusion weights are learned, while all pretrained visual encoders remain frozen. Our default configuration uses \(G=3\) encoder groups: DINOv3, InternViT, and RAE-DiT.

We supervise the fused representation using a parameter-free consensus geometry. Let \(M\) be the total number of selected branches. The teacher similarity is defined as

\begin{equation}
T_{ij}
=
\frac{1}{M}
\sum_{m=1}^{M}
\left\langle
\hat{h}_i^{(m)},\hat{h}_j^{(m)}
\right\rangle.
\end{equation}

Our default configuration uses \(M=7\) branches (three from DINOv3, three from InternViT, and one from RAE-DiT), with each branch contributing equally to the teacher geometry. The main objective preserves the teacher-defined top-\(k\) neighborhoods:

\begin{equation}
\mathcal{L}_{\mathrm{local}}
=
-\frac{1}{B}
\sum_{i=1}^{B}
\log
\sum_{j\in\mathcal{N}_k(i)}
P^{\tau_s}
\left(
\hat{F}\hat{F}^{\top}
\right)_{ij},
\end{equation}

where \(\mathcal{N}_k(i)\) denotes the top-\(k\) neighbors under \(T\), \(\hat{F}\) stacks the \(L_2\)-normalized fused embeddings of the batch, and \(P^{\tau_s}\) applies a row-wise softmax at temperature \(\tau_s\) to the resulting similarity matrix. We complement this objective with forward-KL distribution matching \(\mathcal{L}_{\mathrm{global}}\) and group-consistency regularization \(\mathcal{L}_{\mathrm{branch}}\): 
\begin{equation}
\mathcal{L}_{\mathrm{S0}}
=
\lambda_l\mathcal{L}_{\mathrm{local}}
+
\lambda_g\mathcal{L}_{\mathrm{global}}
+
\lambda_b\mathcal{L}_{\mathrm{branch}}.
\end{equation}

The local term directly preserves retrieval-relevant neighborhoods, while the global and branch terms regularize the broader consensus geometry and prevent the fused representation from discarding an encoder group, respectively.

\subsection{Neural-to-Image Alignment}

Stage 1 aligns modality-specific neural encoders with the image manifold learned in Stage 0. Given a neural recording \(b_i^{(r)}\), the corresponding encoder maps it to a \(d\)-dimensional embedding \(e_i^{(r)}\). The image-side projection and hierarchical fusion modules are initialized from Stage 0 and remain trainable during neural alignment, so that the manifold can adapt to what is decodable from neural signals; Stage 0 therefore provides an initialization rather than a fixed target.

For a batch of paired neural and image embeddings, we compute cosine-similarity logits

\begin{equation}
\ell_{ij}^{(r)}
=
s
\left\langle
\hat{e}_i^{(r)},
\hat{f}_j
\right\rangle,
\end{equation}

where \(s\) is a learnable logit scale. The alignment objective combines a symmetric contrastive loss with a hard-negative margin term:

\begin{equation}
\mathcal{L}_{\mathrm{S1}}
=
\mathcal{L}_{\mathrm{CLIP}}^{\mathrm{sc}}
+
\lambda_m
\mathcal{L}_{\mathrm{margin}}.
\end{equation}

The contrastive term assigns a reduced weight to off-diagonal negatives from the same object category. This prevents different images of the same concept from being repelled as strongly as unrelated images. The margin term further separates each positive pair from its hardest incorrect match in both neural-to-image and image-to-neural directions. Together, the two objectives preserve instance-level discrimination while retaining meaningful within-category structure.

\subsection{Transformer-Based Reconstruction}

Stage 2 reconstructs images from EEG signals. We initialize the generator from a REPA-pretrained SiT-XL model~\citep{ma2024sit,yu2025repa}. The EEG encoder trained in Stage 1 is frozen, while the SiT generator and its conditioning module are fine-tuned.

Rather than predicting an absolute condition directly, we parameterize each EEG condition as a residual from a shared learnable null condition. Given the aligned EEG representation \(e^{(\mathrm{EEG})}\in\mathbb{R}^{d}\), the condition embedder predicts

\begin{equation}
\Delta c
=
g_{\mathrm{cond}}
\left(
e^{(\mathrm{EEG})}
\right),
\qquad
c_{\mathrm{EEG}}
=
c_{\varnothing}
+
\Delta c,
\end{equation}

where \(c_{\varnothing}\) is a learnable null condition. This residual parameterization provides a shared conditioning reference and stabilizes EEG-conditioned generator fine-tuning. The condition embedder \(g_{\mathrm{cond}}\) is a two-layer MLP with a GELU nonlinearity, and \(c_{\mathrm{EEG}}\) enters the generator through adaptive layer normalization in place of the class embedding. The generator therefore receives a single EEG-derived vector, with no access to the paired image embedding used during Stage 1 alignment.

Given an interpolated image latent \(z_t\), timestep \(t\), and condition \(c\), the conditional SiT predicts the target velocity:

\begin{equation}
\hat{v}_t
=
v_{\theta}
\left(
z_t,t,c
\right).
\end{equation}

During fine-tuning, we retain the representation-alignment objective introduced by REPA. An intermediate SiT representation is projected and aligned with a frozen DINOv2 representation of the corresponding target image. The complete Stage 2 objective is

\begin{equation}
\mathcal{L}_{\mathrm{S2}}
=
\mathcal{L}_{\mathrm{flow}}
+
\lambda_r
\mathcal{L}_{\mathrm{REPA}},
\end{equation}

where

\begin{equation}
\mathcal{L}_{\mathrm{flow}}
=
\mathbb{E}
\left[
\left\|
v_{\theta}(z_t,t,c)-v_t
\right\|_2^2
\right].
\end{equation}

Every evaluated EEG condition, including those derived from prior systems, goes through the same Stage~2 procedure: identical generator initialization, condition embedder architecture, optimization schedule, and sampling configuration. Only the frozen Stage~1 encoder differs across conditions, so reconstruction differences reflect the neural condition, as used through this interface, rather than the generative pipeline.
\section{Experiments}
\label{sec:experiments}

We evaluate retrieval and reconstruction under controlled protocols and analyze which representation properties support each task. Interventions on the candidate pool, the image target, the EEG input, the encoder objective, and the conditioning path carry the main evidence; stimulus-level tests within conditions and exploratory analyses across conditions support them. The results reveal an asymmetry: retrieval is associated with linearly accessible content together with EEG--image alignment, whereas reconstruction is most strongly associated with content accessible through a nonlinear pathway.

\subsection{Setup and Quantitative Results}
\label{sec:main_results}

\paragraph{Setup.}
We evaluate 200-way zero-shot retrieval on THINGS-EEG and THINGS-MEG and EEG-to-image reconstruction on THINGS-EEG. EEG inputs use the 27-channel OPT configuration at \(250\) Hz, retaining the first \(200\) samples (\(800\) ms). Stage~0 and Stage~1 are trained only on the \(16{,}540\) training stimuli; images of the \(200\) test concepts are never used. SAMGA is re-trained with exactly the same preprocessing, splits, optimization, fixed \(50\)-epoch schedule, seeds, and final-epoch checkpoint rule as our method; other baselines use their published results.

For controlled reconstruction, each frozen EEG encoder conditions the same REPA-pretrained SiT under an identical Stage~2 protocol. Every condition is pooled to a single vector and injected through adaptive layer normalization (Appendix~A.4). We use one vector because each compared method retrieves with a single embedding; with one key, cross-attention would reduce to a condition-dependent bias shared by all tokens. The reconstruction comparison therefore measures how usable each condition is under this interface rather than its intrinsic information content: methods with native multi-token conditioning could rank differently, and the comparison ranks EEG conditions without locating them between unconditioned and image-conditioned generation. Analyses requiring a single reconstruction score average the eight metrics after mapping each to a scale on which \(0\) is chance and \(1\) is perfect similarity (Appendix~A.5).
Further details are in the Appendix.

\paragraph{Retrieval.}
Our method outperforms the protocol-matched SAMGA in all four settings, reaching \(95.8\%\) intra-subject and \(28.5\%\) inter-subject Top-1 on THINGS-EEG and \(59.7\%\) and \(5.2\%\) on THINGS-MEG (Table~\ref{tab:retrieval_main}).

\begin{table*}[t]
\centering
\begingroup
\small
\setlength{\tabcolsep}{4.2pt}
\renewcommand{\arraystretch}{0.95}

\begin{tabular*}{\textwidth}{
@{\extracolsep{\fill}}
l
cccc
cccc
@{}
}
\toprule
& \multicolumn{4}{c}{THINGS-EEG}
& \multicolumn{4}{c}{THINGS-MEG} \\
\cmidrule(lr){2-5}
\cmidrule(lr){6-9}

Method
& \multicolumn{2}{c}{Intra-subject}
& \multicolumn{2}{c}{Inter-subject}
& \multicolumn{2}{c}{Intra-subject}
& \multicolumn{2}{c}{Inter-subject} \\

& T-1 \(\uparrow\) & T-5 \(\uparrow\)
& T-1 \(\uparrow\) & T-5 \(\uparrow\)
& T-1 \(\uparrow\) & T-5 \(\uparrow\)
& T-1 \(\uparrow\) & T-5 \(\uparrow\) \\
\midrule

UBP
& 50.9 & 79.7
& 12.4 & 33.4
& 12.8 & 36.0
& 2.2 & 10.4 \\

NeuroBridge
& 63.2 & 89.9
& 19.0 & 45.9
& 26.7 & 55.2
& 3.4 & 12.8 \\

HyFI
& 68.2 & 91.9
& 15.1 & 37.2
& 35.8 & 64.6
& 3.2 & 11.5 \\

Shallow
& 82.6 & 97.7
& 22.4 & 50.8
& 45.3 & 71.1
& 3.8 & 13.3 \\

SAMGA\textsuperscript{\(\dagger\)}
& 90.7 & 99.2
& 24.4 & 55.1
& 46.1 & 72.7
& 3.7 & 15.0 \\

\textbf{Ours}
& \textbf{95.8} & \textbf{99.8}
& \textbf{28.5} & \textbf{58.9}
& \textbf{59.7} & \textbf{82.6}
& \textbf{5.2} & \textbf{17.8} \\

\bottomrule
\end{tabular*}

\caption{
Average 200-way zero-shot retrieval accuracy (\%) on THINGS-EEG and THINGS-MEG. Published results are used for UBP, NeuroBridge, HyFI, and Shallow. SAMGA\textsuperscript{\(\dagger\)} is re-trained using exactly the same preprocessing, splits, optimization, seeds, fixed \(50\)-epoch schedule, and checkpoint rule as our method. SAMGA and our method are averaged over five seeds. Subject-wise results and variability are in the Appendix.
}
\label{tab:retrieval_main}

\endgroup
\end{table*}

\begin{figure*}[t]
    \centering
    \includegraphics[width=\textwidth]
    {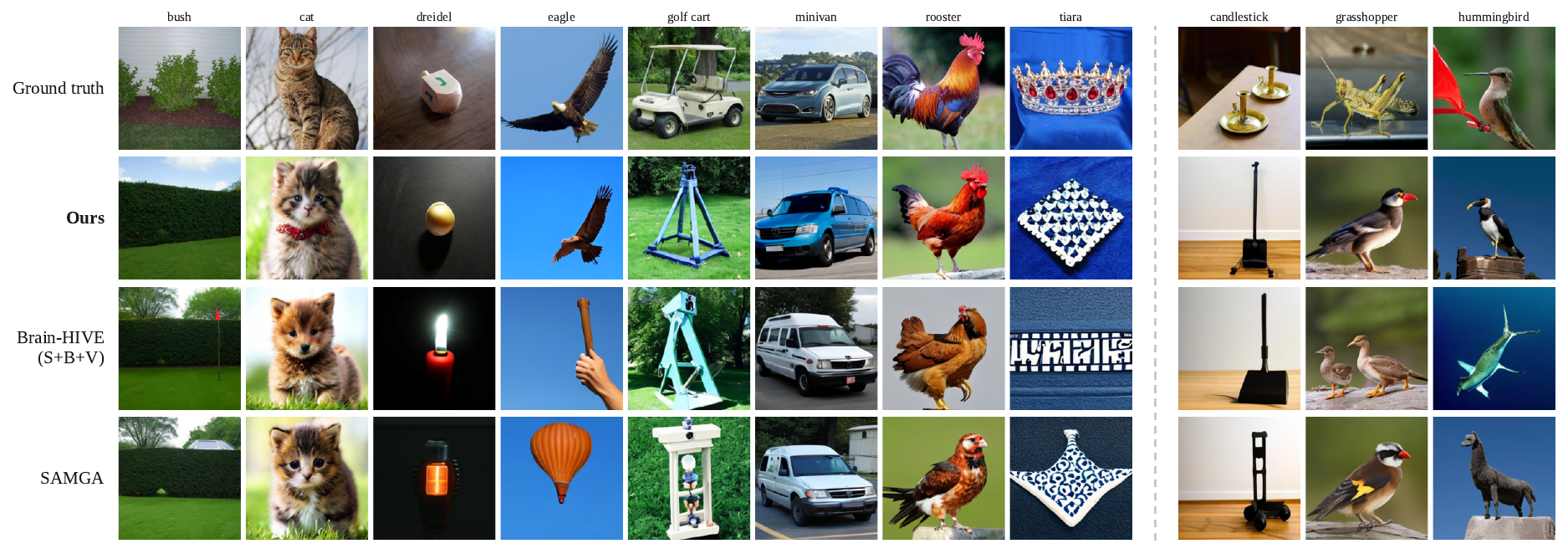}
    \caption{
    Qualitative EEG-to-image reconstruction for subject~8 (\emph{sub-08})
    under the shared-generator protocol. Rows show the ground-truth image,
    Ours, Brain-HIVE (S+B+V), and SAMGA. All methods use the same EEG inputs,
    generator architecture, and sampling settings. The three rightmost columns
    show failure cases.
    }
    \label{fig:reconstruction_qualitative}
\end{figure*}

\paragraph{Shared-generator reconstruction.}
Our condition achieves the best value on every reported metric (Table~\ref{tab:reconstruction_main}; examples in Fig.~\ref{fig:reconstruction_qualitative}). Ours-512 matches the \(512\)-dimensional conditions of SAMGA and NeuroBridge yet outperforms both on every metric, so the improvement is not explained by condition dimensionality.

Stage~0 provides a direct test of the dissociation examined in this paper. It raises intra-subject retrieval from \(.912\) to \(.958\) and improves both content measures and CKA (Table~\ref{tab:manifold_ablation}), yet none of its reconstruction differences survives correction (\(p\ge.107\)). Unlike the condition-level associations reported later, this is an intervention on a single design component with everything else fixed: a change that substantially improves retrieval leaves reconstruction statistically unchanged. The same holds for an intervention on the EEG input: widening it from \(27\) to \(63\) channels and from \(200\) to \(250\) samples lowers retrieval by \(3.8\) points while leaving reconstruction unchanged (\(\Delta=-.0001\), 95\% CI \(\pm.004\); Appendix~B.3). Consistently, the remaining rankings also differ: SAMGA retrieves better than Brain-HIVE S+B+V but reconstructs worse on several metrics, and across the six prior conditions retrieval and the aggregate reconstruction score are unrelated in rank (\(\rho=-.03\)). Training the encoder for reconstruction does not change this picture either (Section~\ref{sec:manifold_ablation}).

\begin{table*}[t]
\centering
\begingroup
\small
\setlength{\tabcolsep}{1.2pt}
\renewcommand{\arraystretch}{0.95}
\newcommand{\sd}[1]{{\fontsize{9}{10}\selectfont$\pm$#1}}

\begin{tabular*}{\textwidth}{
@{\extracolsep{\fill}}
lccccccccc
@{}
}
\toprule
Condition
& Ret.\ T-1 \(\uparrow\)
& PixCorr \(\uparrow\)
& SSIM \(\uparrow\)
& AlexNet-2 \(\uparrow\)
& AlexNet-5 \(\uparrow\)
& Inception \(\uparrow\)
& CLIP \(\uparrow\)
& EffNet \(\downarrow\)
& SwAV \(\downarrow\) \\
\midrule

HyFI
& .682
& .149\sd{.034} & .341\sd{.018} & .768\sd{.071} & .806\sd{.072}
& .709\sd{.048} & .728\sd{.048} & .874\sd{.030} & .553\sd{.027} \\

CogCapPro
& .612
& .172\sd{.021} & .373\sd{.018} & .853\sd{.015} & .897\sd{.015}
& .774\sd{.024} & .800\sd{.023} & .841\sd{.014} & .529\sd{.012} \\

NeuroBridge
& .632
& .218\sd{.019} & .369\sd{.013} & .881\sd{.016} & .916\sd{.014}
& .785\sd{.024} & .812\sd{.023} & .828\sd{.020} & .513\sd{.016} \\

SAMGA
& .907
& .221\sd{.018} & .372\sd{.011} & .883\sd{.017} & .911\sd{.013}
& .772\sd{.025} & .803\sd{.023} & .828\sd{.018} & .511\sd{.015} \\

Brain-HIVE (H14+B32)
& .506
& .219\sd{.019} & .358\sd{.017} & .886\sd{.019} & .920\sd{.019}
& .790\sd{.034} & .810\sd{.027} & .818\sd{.026} & .503\sd{.020} \\

Brain-HIVE (S+B+V)
& .789
& .255\sd{.024} & .366\sd{.016} & .899\sd{.017} & .926\sd{.015}
& .794\sd{.029} & .812\sd{.028} & .818\sd{.022} & .503\sd{.017} \\

\midrule

Ours w/o Stage~0
& .912
& .269\sd{.021} & .381\sd{.012} & .920\sd{.013} & .944\sd{.011}
& .817\sd{.027} & .839\sd{.019} & .800\sd{.020} & .485\sd{.014} \\

Ours-512
& .937
& .268\sd{.023} & .384\sd{.011} & \textbf{.922}\sd{.011}
& \textbf{.946}\sd{.009}
& \textbf{.820}\sd{.026} & .837\sd{.017} & .801\sd{.017} & .488\sd{.014} \\

\textbf{Ours}
& \textbf{.958}
& \textbf{.271}\sd{.021}
& \textbf{.385}\sd{.011}
& \textbf{.922}\sd{.013}
& .944\sd{.013}
& .818\sd{.024}
& \textbf{.840}\sd{.022}
& \textbf{.795}\sd{.022}
& \textbf{.483}\sd{.016} \\

\midrule

Holm \(p\) vs.\ S+B+V
& --
& \textbf{.022}
& \textbf{.022}
& \textbf{.022}
& \textbf{.022}
& \textbf{.022}
& \textbf{.022}
& \textbf{.022}
& \textbf{.022} \\

Holm \(p\) vs.\ w/o Stage~0
& --
& 1.000
& .516
& .588
& 1.000
& 1.000
& 1.000
& .107
& .588 \\

\bottomrule
\end{tabular*}

\caption{
Controlled comparison of EEG conditions on THINGS-EEG, each fine-tuning the same REPA-pretrained SiT under an identical Stage~2 protocol (5 seeds \(\times\) 10 subjects); values are subject means \(\pm\) between-subject SD. Ours-512 is a capacity control matching the \(512\)-dimensional conditions of SAMGA and NeuroBridge. Ret.\ T-1 is pre-generative intra-subject retrieval Top-1; S+B+V is Brain-HIVE SynCLR+B32+VAE. Higher is better except EffNet and SwAV. Bottom rows give Holm-adjusted \(p\)-values from subject-wise paired Wilcoxon tests over eleven measures. All eight share \(p=.022\), the smallest value a rank-based test can reach at \(n=10\), because each improves for all ten subjects.
}
\label{tab:reconstruction_main}

\endgroup
\end{table*}

\subsection{What Retrieval Measures}
\label{sec:retrieval_analysis}

\begin{table}[!t]
\centering
\small
\setlength{\tabcolsep}{3.5pt}
\begin{tabular}{@{}lcccc@{}}
\toprule
Target representation & Natural & Alt.\ photo & Regen. & Ceiling \\
\midrule
\multicolumn{5}{@{}l}{\emph{Ceiling \(>\) .06: EEG-side statements}} \\
SigLIP2 only          & .479 & .154 & .115 & .831 \\
DiT14 only            & .679 & .174 & .121 & .679 \\
CLIP-RN50 only        & .489 & .154 & .106 & .608 \\
DINOv3+SigLIP2+DiT14  & .941 & --   & .051 & .582 \\ DINOv3+SigLIP2        & .938 & --   & .044 & .564 \\ 
InternViT+DiT14       & .906 & .150 & .114 & .410 \\
DINOv3+CLIP-RN50      & .931 & --   & .033 & .260 \\ 
InternViT only        & .909 & .134 & .102 & .225 \\
\midrule
\multicolumn{5}{@{}l}{\emph{Ceiling \(\le\) .06: limited by the target}} \\
FULL (7-branch, ours) & .955 & .028 & .031 & .055 \\
DINOv3+DiT14          & .938 & .016 & .018 & .044 \\
DINOv3+InternViT      & .930 & --   & .019 & .027 \\ 
DINOv3 only           & .852 & .004 & .006 & .006 \\
\bottomrule
\end{tabular}
\caption{
Candidate-pool intervention on THINGS-EEG: ten-subject 200-way Top-1 with the
EEG queries fixed (chance \(.005\)). Natural: the images shown during
recording. Alt.\ photo: another real photograph of each concept. Regen.: a
FLUX regeneration from one template and one seed. Ceiling: the aligned image
representation alone retrieving each photograph's regeneration
(Appendix~B.2). All pool columns come from one alignment run (seed 42), hence
\(.955\) for ours. Dashes: not in Appendix~B.1.
}
\label{tab:candidate_pool}
\end{table}

\paragraph{Candidate-pool dependence.}
The standard protocol~\citep{song2024decoding} ranks the \(200\) test images,
one per unseen concept, by cosine similarity to each trial-averaged EEG query
and scores a hit when the top-ranked image is the one shown during recording.
We keep the queries and the scoring and replace only the candidates, so that
each concept's candidate becomes another image of the same concept: a FLUX
regeneration from one prompt template in which only the category name is
substituted, under one seed for all \(200\) categories, or a different real
THINGS photograph of the concept, drawn with a fixed seed. Both pools are
uniformly difficult (Table~\ref{tab:candidate_pool}) and collapse retrieval
alike: \(.028\) versus \(.031\) for our target (\(p=.51\)), with \(r=.99\)
across \(23\) configurations (Appendix~B.1). Because the real-photograph pool
involves no generator, the collapse reflects instance replacement rather than
a shift from natural to generated images. Because Stage~2 keeps the encoder
frozen, these accuracies are also those of the complete framework.

Ceilings show where appearance-invariant content is lost (Appendix~B.2). The
DINOv3 features on which every top natural-pool target builds have none: their
frozen ceiling is at chance (\(.000\)--\(.010\) per block), and DINOv3 alone
keeps \(.006\) after alignment. Partner branches add such content, but in the
strongest fused targets alignment to EEG removes much of it: Stage~1 lowers
the ceiling of DINOv3+SigLIP2 from \(.865\) to \(.564\), of DINOv3+CLIP-RN50
from \(.655\) to \(.260\), and of ours from \(.125\) to \(.055\), consistent
with appearance-invariant content transferring poorly from EEG
(Appendix~C.2). The four DINOv3-dominated targets, ours included, are left
with a ceiling of at most \(.055\), so their collapse reflects the target
rather than EEG. Ours still reaches \(.955\) on natural images, so
appearance-invariant content is a very small share of that accuracy. This does
not make such targets non-semantic: DINOv3 alone still yields semantically
faithful reconstructions (CLIP two-way accuracy \(.825\), against \(.840\) for
ours; Appendix~E.3), so its category content is not absent, only unreadable
by cosine retrieval. For the eight targets with a substantial ceiling
(\(.23\)--\(.83\)), EEG attains only \(8\)--\(45\%\) of it, and SigLIP2 and
DiT14, among the weakest natural-pool targets, have the two highest ceilings
and become the two strongest on the regenerated pool. Natural-image retrieval thus depends strongly on the candidate pool and
largely reflects instance-level visual matching.

\paragraph{Linear content and alignment.}
We summarize linearly accessible low-level and appearance-controlled category
content together with EEG--image alignment, measured by linear CKA, as

\begin{equation}
S_{\mathrm{ret}}
=
\left(
R^{2,\mathrm{ridge}}_{\mathrm{low}}
+
R^{2,\mathrm{ridge}}_{\mathrm{FLUX}}
\right)
\mathrm{CKA}.
\label{eq:retrieval_joint}
\end{equation}

Linear CKA compares the cosine similarity structure that retrieval ranks
(Appendix~A.8). Across \(22\) conditions, \(S_{\mathrm{ret}}\) achieves a
leave-one-condition-out Spearman correlation of \(\rho=.817\). A ridge
commonality analysis agrees that low-level decodability alone does not explain
retrieval; because the allocation of unique and shared variance changes
between ridge and RFF probes, we report the decomposition in the Appendix.
\(S_{\mathrm{ret}}\) was selected from a broader candidate family and is an
exploratory summary; it remains significant when each of fourteen method,
branch, or block families is left out, including the in-house block, which
leaves the published methods alone (Appendix~E.4).

\subsection{What Reconstruction Needs}
\label{sec:reconstruction_analysis}

\paragraph{Nonlinear accessibility.}
Across \(26\) conditions, replacing ridge with RFF produces no improvement
for low-level pixels (\(\Delta R^2=-.0010\), \(13/26\) positive,
\(p=.485\)) but increases VAE, CLIP, and FLUX decodability by \(+.0098\),
\(+.0251\), and \(+.0297\); VAE improves in \(25/26\) conditions and CLIP and
FLUX in all \(26\) (\(p<.0001\)). The gain thus grows monotonically with the
semantic character of the target, and the unchanged low-level axis serves as a
negative control: a probe that merely fit more flexibly would have improved it
too. This establishes an accessibility difference between probes, not that the
neural code is intrinsically nonlinear.

\paragraph{Accessible content predicts reconstruction.}
For the \(13\) shared-generator conditions we define

\begin{equation}
S_{\mathrm{rec}}
=
\sqrt{
R^{2,\mathrm{RFF}}_{\mathrm{low}}
R^{2,\mathrm{RFF}}_{\mathrm{FLUX}}
}.
\label{eq:reconstruction_joint}
\end{equation}

\(S_{\mathrm{rec}}\) correlates with reconstruction at \(\rho=.885\)
(\(p=.0001\)), with leave-one-condition-out \(\rho=.850\). Additive and
bottleneck-like forms give comparable results (leave-one-out \(\rho=.82\)--\(.86\);
Appendix~C.4), so the geometric mean is a compact summary rather than a
uniquely identified law. Only the choice among nine forms used all
conditions, and free parameters were fit inside each fold (Appendix~C.4); even
so, \(S_{\mathrm{rec}}\)'s exact \(p=.00014\) survives Bonferroni correction
over all \(116\) candidate predictors and forms. It also tracks
each of the eight metrics separately (leave-one-condition-out
\(\rho=.64\)--\(.89\), all Holm-significant).
Nonlinearly accessible content is the strongest observed predictor of
reconstruction, whereas CKA alone shows no detectable condition-level
association (\(\rho=-.091\), \(p=.78\)).

Probe accessibility alone does not show that the generator uses this
information. Replacing GELU in the condition embedder with an identity mapping
lowers our reconstruction score by \(.0190\) in all ten subjects
(\(p=.0020\)). Because a stronger condition has more to lose, we compare
relative losses: \(3.45\%\) for ours against \(1.46\%\) for Brain-HIVE
(S+B+V), larger in \(9/10\) subjects (\(p=.0039\); Appendix~B.4). Since the
diffusion transformer is itself nonlinear, this shows that removing one
specific nonlinear access path degrades reconstruction, not that all
nonlinear processing happens in the embedder; nor does it show that the
embedder reads the same information the RFF probes measure.

\subsection{Shared Content and Retrieval-Selective Alignment}
\label{sec:cross_task}

For the \(12\) conditions with all four measurements available, we define

\begin{equation}
C_{\mathrm{ridge}}
=
R^{2,\mathrm{ridge}}_{\mathrm{low}}
+
R^{2,\mathrm{ridge}}_{\mathrm{FLUX}},
\quad
C_{\mathrm{RFF}}
=
\sqrt{
R^{2,\mathrm{RFF}}_{\mathrm{low}}
R^{2,\mathrm{RFF}}_{\mathrm{FLUX}}
}.
\label{eq:cross_task_content}
\end{equation}

\begin{table}[t]
\centering
\begingroup
\fontsize{9}{10.5}\selectfont
\setlength{\tabcolsep}{2.0pt}
\renewcommand{\arraystretch}{1.05}

\begin{tabular}{lccc}
\toprule
Predictor
& \(\rho_{\rm ret}\)
& \(\rho_{\rm rec}\)
& \(\Delta\) [95\% CI] \\
\midrule

\(C_{\mathrm{ridge}}\)
& .515 & .678
& \(-.163\) [\(-.821,.388\)] \\

\(C_{\mathrm{RFF}}\)
& .816 & .867
& \(-.051\) [\(-.483,.331\)] \\

\midrule

\(C_{\mathrm{ridge}}\!\times\!\mathrm{CKA}\)
& .767 & .364
& \(+.403\) [\(+.037,.932\)] \\

\(C_{\mathrm{RFF}}\!\times\!\mathrm{CKA}\)
& .935 & .469
& \(+.467\) [\(+.023,1.122\)] \\

\midrule

CKA
& .543 & \(-.091\)
& \(+.634\) [\(-.071,1.229\)] \\

\bottomrule
\end{tabular}

\caption{
Cross-task associations over the common \(12\)-condition subset.
\(\Delta\) is the retrieval minus reconstruction correlation; intervals use
paired bootstrap over conditions. Because the conditions include nested
variants of the same backbone, the intervals are optimistic and we interpret
the pattern across rows rather than individual intervals. Predictor analyses
are exploratory.
}
\label{tab:cross_task}

\endgroup
\end{table}

Content-only predictors are associated with both tasks and, if anything, lean
toward reconstruction, and neither between-task difference excludes zero.
Content accessibility is therefore not retrieval specific, under either probe.

Alignment behaves differently. CKA alone is associated with retrieval but not
reconstruction, a comparison that involves no choice of combination form, and
combining either content score with CKA yields a retrieval-selective
predictor (\(\Delta=.403\) and \(.467\); Table~\ref{tab:cross_task}).
Holding the nonlinear content definition fixed, adding CKA changes the
retrieval association by \(+.119\) (interval including zero) while reducing
the reconstruction association by \(-.399\) (CI \([-.971,-.029]\)); the
difference between these incremental effects remains uncertain
(\(+.518\), CI \([-.014,1.466]\)).

This pattern is not an artifact of how the summaries were chosen:
\(C_{\mathrm{RFF}}\) was selected for its association with reconstruction, yet
combining it with CKA yields the strongest retrieval selectivity in
Table~\ref{tab:cross_task}, the opposite of what a retrieval-driven selection
would produce. Accessible visual content is thus shared across the two tasks,
whereas combining content with alignment produces a retrieval-selective
predictor. This does not establish that CKA alone is causal or retrieval
specific, but it is consistent with the structural difference between the
tasks: retrieval scores an EEG--image pair, whereas the generator receives
only a single EEG-derived vector.

\paragraph{Within conditions.}
The associations above are computed over few, partly nested conditions, so we
also test the same distinction across stimuli within each condition, where the
condition set plays no role (Appendix~D). Stimulus-level alignment, a row-wise
alternative to CKA given by the correlation between a stimulus's EEG and image
similarity profiles, predicts the retrieval margin in all six conditions
tested (\(t=8.1\)--\(17.6\)), but once the margin is controlled its
association with reconstruction vanishes in five of six.
Appearance-controlled category content, in contrast, predicts reconstruction
in all seven conditions tested. Alignment is thus retrieval-selective without
any choice of combination form or condition set.

\subsection{Ablation Studies}
\label{sec:manifold_ablation}

\begin{table}[t]
\centering
\small
\setlength{\tabcolsep}{3pt}
\begin{tabular}{lcccc}
\toprule
Configuration
& Top-1
& \(R^2_{\mathrm{low}}\)
& \(R^2_{\mathrm{FLUX}}\)
& CKA \\
\midrule

\multicolumn{5}{l}{\textit{Stage~0 objectives}} \\

No Stage~0
& .911 & .271 & .046 & .587 \\

\;+ global
& .916 & .274$^{*}$ & .046 & .595$^{**}$ \\

\;+ local
& .952$^{**}$ & .284$^{**}$ & .047$^{**}$ & .626$^{**}$ \\

\;+ group
& .958 & .286 & .047 & .623$^{**\downarrow}$ \\

\midrule

\multicolumn{5}{l}{\textit{Spatial aggregation}} \\

Global pooling
& .632 & .262 & .037 & .600 \\

\;+ \(2{\times}2\)
& .827$^{**}$ & .293$^{**}$ & .040$^{**}$ & .610 \\

\;+ \(3{\times}3\)
& .851 & .285$^{*\downarrow}$ & .041$^{**}$ & .588$^{**\downarrow}$ \\

\bottomrule
\end{tabular}

\caption{
Stage~0 and spatial-pyramid ablations on THINGS-EEG. Superscripts denote
paired Wilcoxon tests against the preceding row (\(^{*}p<.05\),
\(^{**}p<.01\)); \(\downarrow\) marks a significant decrease. The two blocks
use different fixed backbones.
}
\label{tab:manifold_ablation}
\end{table}

\paragraph{Stage~0 and spatial aggregation.}
The local objective provides the largest Stage~0 gain, improving retrieval, both content measures, and CKA. Group consistency adds a small retrieval gain but a significant, numerically negligible CKA reduction, so Stage~0 does not improve retrieval by monotonically maximizing alignment.

In the spatial pyramid, the \(2{\times}2\) level produces the dominant gain, and \(3{\times}3\) adds retrieval at a small cost in low-level content and CKA.

\paragraph{Encoder objective.}
Every condition in Table~\ref{tab:reconstruction_main} is a frozen encoder trained for retrieval. To test whether training for reconstruction changes this picture, we vary only the encoder objective under the same Stage~2 protocol (Table~\ref{tab:objective}). Back-propagating the reconstruction loss into the encoder while keeping the alignment loss leaves reconstruction unchanged (\(\Delta=-.0008\)). Unfreezing the aligned encoder and training it for reconstruction alone lowers reconstruction by \(7.5\%\) and retrieval from \(95.5\%\) to \(90.1\%\), and an encoder trained for reconstruction from scratch loses \(22\%\); both fall on all eight metrics. Training for alignment thus already learns the content that reconstruction uses, and freezing the aligned encoder costs nothing.

\begin{table}[t]
\centering
\small
\setlength{\tabcolsep}{4pt}
\begin{tabular}{@{}lccccc@{}}
\toprule
Encoder objective & Ret. & Low & High & Overall & \(\Delta\) \\
\midrule
Alignment, frozen (ours)   & 95.5 & .597 & .510 & .553 & -- \\
Alignment + recon., joint  & 96.1 & .596 & .509 & .552 & \(-.0008\) \\
Alignment, then unfrozen   & 90.1 & .551 & .472 & .512 & \(-.0416\) \\
Recon.\ only, from scratch & 0.6  & .459 & .409 & .434 & \(-.1196\) \\
\bottomrule
\end{tabular}
\caption{
Encoder objective under the shared Stage~2 protocol (ten subjects, five sampling seeds). Ret.: intra-subject Top-1 (\%) of the encoder after Stage~2; the frozen encoder comes from the alignment run of Table~\ref{tab:candidate_pool}, hence \(95.5\) rather than the five-seed \(95.8\) of Table~\ref{tab:retrieval_main}. Low, High, and Overall average the four low-level, the four high-level, and all eight metrics on the chance-corrected \(0\)--\(1\) scale of Appendix~A.5. \(\Delta\): Overall relative to ours.
}
\label{tab:objective}
\end{table}

\paragraph{Analysis and design.}
These results connect the analysis to the design. Low-level content relates to both tasks, and the spatial pyramid raises it over global pooling (\(R^2_{\mathrm{low}}\) from \(.262\) to \(.285\); Table~\ref{tab:manifold_ablation}). DINOv3 carries almost no linearly readable appearance-invariant content (Appendix~B.2), and adding the InternViT and RAE-DiT branches raises the high-level reconstruction score from \(.490\) for DINOv3 alone to \(.509\) (Appendix~E.3). Training the encoder for alignment loses nothing for reconstruction (Table~\ref{tab:objective}), and removing the condition embedder's nonlinearity degrades generation (Appendix~B.4).
\section{Conclusion}
We asked what natural-image retrieval measures and whether the same information supports generation. Replacing each candidate with another image of its concept, generated or real, collapses retrieval: the DINOv3 features on which the strongest targets build carry almost no appearance-invariant content that cosine retrieval can read, and what other branches add is largely lost on the way to EEG, our own target included. Natural-image retrieval therefore largely reflects instance-level matching rather than directly measuring semantic decoding. Under a shared-generator protocol, learning our fused image target and changing the EEG input shift retrieval while leaving reconstruction statistically unchanged, and training the encoder for reconstruction does not help. Analyses within and across conditions indicate that decodable visual content relates to both tasks, whereas EEG--image alignment relates to retrieval alone; reconstruction is instead most closely associated with category information that nonlinear readouts recover, and, separately, removing the condition embedder's nonlinearity degrades generation.

Guided by these findings, our framework learns a fused image target from complementary frozen encoders and fine-tunes a representation-aligned diffusion transformer directly on the aligned EEG condition. The condition-level analyses are exploratory and limited by the number of available conditions, and the shared single-vector interface ranks conditions without locating them between unconditioned and image-conditioned generation. Extending the analysis to further datasets, modalities, and multi-token conditioning interfaces is left to future work.

\bibliography{main_bib}

\end{document}